\documentclass[trackchanges, preprint2]{aastex701}
\usepackage{tabularray}
\usepackage{booktabs}
\usepackage{threeparttable}
\usepackage{multirow}
\usepackage{caption}

\begin{document}

\title{Hierarchical Clustering in a Simulated NGC 628 Galaxy}

\author[0009-0004-0214-1197]{Tamara R. Koletic}
\email{koletict@mcmaster.ca}
\affiliation{Department of Physics and Astronomy, McMaster University, Hamilton, ON L8S 4M1}
\email[show]{koletict@mcmaster.ca} 

\correspondingauthor{Tamara R. Koletic}

\author[0000-0002-3033-3426]{Rachel Pillsworth}
\email{pillswor@mcmaster.ca}
\affiliation{Department of Physics and Astronomy, McMaster University, Hamilton, ON L8S 4M1}

\author[0000-0002-7605-2961]{Ralph E. Pudritz}
\email{pudritz@mcmaster.ca}
\affiliation{Department of Physics and Astronomy, McMaster University, Hamilton, ON L8S 4M1}
\affiliation{Origins Institute, McMaster University, Hamilton, ON L8S 4M1\\}

%% Use the \collaboration command to identify collaborations. This command
%% takes an optional argument that is either a number or the word "all"
%% which tells the compiler how many of the authors above the command to
%% show. For example "\collaboration[all]{(DELVE Collaboration)}" wil include
%% all the authors above this command.
%%
%% Mark off the abstract in the ``abstract'' environment. 
\begin{abstract}
Spiral galaxies are characterized by their spiral arms. It is well documented that these arms host the majority of star formation in the galaxy, but how exactly star clusters form within the arms, and how the larger galactic environment affects their evolution is still a major question. In this paper, we simulated an NGC 628-like galaxy to investigate the hierarchical spacing of star cluster formation. Our analogue of NGC 628 has no fixed potential. Therefore, we first perform a verification of the galactic dynamics, finding our simulation agrees well with NGC 628. We investigate the cluster spatial two-point correlation function to determine the characteristic spacing of massive star clusters. Our massive clusters are most likely to be located 113 pc away from one another. This spacing matches the theoretical and observed spacing of kpc-scale fragmenting filament nodes, evidence for the theory that massive clusters fragment out of spiral arm-associated kpc-scale filaments. The spatial correlation of clusters on scales between 100 and 2500 pc follows a power-law fit of $-0.85 \pm 0.11$, in agreement with embedded clusters in NGC 628 from JWST and HST observations. Over time clusters become more randomly distributed, following a shallower power-law slope of $-0.32 \pm 0.04$ (80-100 Myr), following similar trends seen from observations. We attribute this increase in random distribution to spiral arm gas motions and shocks driven by supernovae and spiral arms.

\end{abstract}

%% Keywords should appear after the \end{abstract} command. 
%% The AAS Journals now uses Unified Astronomy Thesaurus (UAT) concepts:
%% https://astrothesaurus.org
%% You will be asked to selected these concepts during the submission process
%% but this old "keyword" functionality is maintained in case authors want
%% to include these concepts in their preprints.
%%
%% You can use the \uat command to link your UAT concepts back its source.
%\keywords{\uat{Galaxies}{573} --- \uat{Cosmology}{343} --- \uat{High Energy astrophysics}{739} --- \uat{Interstellar medium}{847} --- \uat{Stellar astronomy}{1583} --- \uat{Solar physics}{1476}}

%% From the front matter, we move on to the body of the paper.
%% Sections are demarcated by \section and \subsection, respectively.
%% Observe the use of the LaTeX \label
%% command after the \subsection to give a symbolic KEY to the
%% subsection for cross-referencing in a \ref command.
%% You can use LaTeX's \ref and \label commands to keep track of
%% cross-references to sections, equations, tables, and figures.
%% That way, if you change the order of any elements, LaTeX will
%% automatically renumber them.

\section{Introduction}
 Spiral galaxies are governed and defined by the dynamics of their spiral arms---the most pronounced feature of star-forming galaxies \citep{WilliamsSun2022}. These long, curved arms  are the sites for the majority of star formation in the galaxy \citep{WilliamsSun2022, Dobbs_Jinichi_2014, Louie_2013, Elmegreen_2011}. The big question regarding galactic environments, which include spiral arms, rings, and bars, is how they affect the properties and evolution of giant molecular clouds and the star formation within them \citep{WilliamsSun2022, Henshaw_2020, chevance_lifecycle_2019, Elmegreen_2011}. 
 
 One of the major unresolved questions of star formation in galaxies is how star clusters form within spiral arms. Various theoretical models for this process have been proposed including triggering by the arms acting as a shockwave \citep{Egusa_2017, Roberts_1969} that compresses gas into dense structures, instigating molecular cloud formation \citep{chevance_lifecycle_2019}. It has also been suggested that the continual motions of the arms promote higher collision rates between pre-existing clouds, inducing further star formation \citep{Fukui_2021}. 
 
 Recent JWST observations of galaxies such as NGC 628 \citep{Temim_2024, Thilker_2023, Whitmore_2023, Kim_2022, WilliamsSun2022, andre_2022} suggest a more complex picture. The arms are not one smooth structure, but are composed of complex, hierarchical substructure in the form of filaments. This hierarchical filament picture has been proposed and investigated in theoretical, computational, and observational works \citep{Koletic_2026, pillsworth_filamentary_2025,Pillsworth_2025_erratum, zhao_filamentary_2024, hacar_initial_2022, Andr__2014, Myers_2009, Elmegreen_2001}. The spiral arms are filamentary in nature, with the filaments forming through the collision of shock fronts driven by supernovae and spiral arms. Star formation coincides with these filaments within the arms more often than not \citep{Dobbs_Jinichi_2014}. Star cluster formation is described as beads on a string, which we relate to the consistent spacing of fragmenting filament nodes \citep{Elmegreen_2011, Roberts_1969}. The spiral motions work further to affect the location of star clusters by scattering them through the galaxy once they become un-embedded from the gas in which they form.

Spiral arms can be characterized by a number of different properties such as radial extent, maximum amplitude in Fourier space, co-rotation radius, angular frequency and pattern speed among others \citep{Quinn_2025, WilliamsSun2022, Querejeta_2021, abdeen_2020}. We narrow our focus to the pattern speed which describes the speed of the spiral pattern, the co-rotation radius where matter moves with the arm, and the angular frequency of star clusters which is a measure of the speed of the clusters in the spiral arm at different galactic radii \citep{Speights_2025}. From the pattern speed and star cluster angular frequencies, we calculate the co-rotation radius. We use these properties to compare our simulated NGC 628 galaxy to observations of NGC 628. The point here is to ensure that our simulations agree with the observed galactic dynamics given their role in shaping the star forming ISM \citep{WilliamsSun2022, Louie_2013, Elmegreen_2011, Roberts_1969}. Furthermore, an advantage of our simulation is that it has no fixed potential so although we set the initial dynamics to mimic NGC 628, it is important to check that the dynamics are maintained across hundreds of Myr of simulated galactic evolution.

The point of this paper is to further explore the relationship between spiral arm dynamics, and the birth of star clusters within their molecular clouds. In our previous paper \citep{Koletic_2026}, we developed a simulation of a two-arm spiral galaxy that resembles NGC 628. We demonstrated that the mass distribution function for our simulated clusters matches the cluster mass distribution function of observations of young star clusters in NGC 628. Past members of our research group working with similar initial conditions \citep{pillsworth_filamentary_2025, zhao_filamentary_2024} showed that GMCs form and fragment out of kpc scale filaments, as suggested in other studies \citep{williams_phangs-jwst_2024, Henshaw_2020,Elmegreen_2001}. When star clusters first form they are embedded structures within their natal clouds. It is this stage, known as embedded young star clusters (eYSCs), where they are closely linked to the ISM \citep{lapeer_2026, Kim_2022_2, Lada_2003}. Once they age and are no longer embedded, observations show that they are less associated with the hierarchical ISM;  \citet{lapeer_2026, Menon_2021, Grasha_2017, Grasha_2015} shows that star clusters aged 100-300 Myr are distributed more randomly than eYSCs.  

Our main objective is to determine whether hierarchical fragmentation of the filamentary structure in spiral arms is indeed the most likely mechanism of star cluster formation. To accomplish this quantitatively, we compare the spatial distribution of massive eYSCs within arms with JWST observations to determine the relationship between cluster and fragmenting filament spacings. We also examine the kinematics of clusters and gas in the arms, connecting them with observations and linking them with the formation process of clusters. Spiral arm torques result in angular momentum transport and therefore work to redistribute material, including star clusters, throughout the galactic disk \citep{Quinn_2025, Roskar_2012, Sellwood_Binney_2002}.

%This is most likely due to the effects of the spiral arms redistributing the star clusters throughout the galaxy. 

This work is organized as follows. \S \ref{sec:methods2} outlines the methods we use to select the data only within the spiral arms and our method  for investigating the hierarchy of cluster spatial distribution and the probability of finding clusters separated on increasing spatial scales. In \S \ref{sec:Gal_dynamics} we discuss our verification of the dynamics, calculating the pattern speed, angular frequency of stars, and co-rotation radius. We present our results on the cluster distribution function and kinematics in \S \ref{sec:results2}. \S \ref{sec:discussion2} contains our discussion and comparison to observations, followed by \S \ref{conclusion2} where we conclude our work. 

\section{Data \& Methods}\label{sec:methods2}
In this paper we use our numerical data from our two-arm spiral galaxy simulation that closely resembles NGC 628: \citet{Koletic_2026}. The simulation, run with the magnetohydrodynamic code \textsc{RAMSES} \citep{teyssier_cosmological_2002}, uses a similar galactic disk set up to the Milky Way simulation described in \citet{zhao_filamentary_2024}. In brief, we include a live dark matter halo with $\rm{M}_{DM,halo}=1.074\times 10^{12}~\rm{M}_{\odot}$, R=$205.5$ kpc. We have chosen our initial conditions for our NGC 628-like simulation based on measured NGC 628 properties.  We set the gas mass to ${M}_{gas}$ $ = 1.1 \times 10^{10} \textup{ M}_{\odot}$ \citep{kahre_extinction_2018}, with a radial scale length and scale height of ${R}_{scale} = 3.1 \textup{ kpc}$ and ${z}_{scale} = 0.4 \textup{ kpc}$ respectively \citep{aniyan_resolving_2018}. Our maximum rotation speed is ${v}_{rot}= 180 \pm 9 \textup{ km/s}$ as derived from the THINGS \& HERACLES surveys \citep{aniyan_resolving_2018}. We include an initial, old stellar population with ${v}_{rot} = 180 \textup{ km/s}$ provided to us by Dr. Jerry Sellwood.

To identify clusters of star particles forming out of the dense gas we employ the clustering algorithm HDBSCAN \citep{campello_density-based_2013}. A detailed description of our implementation of HDBSCAN is outlined in our previous paper \citet{Koletic_2026}. We determine the center of the cluster by taking the average of the $x, y$, and $ z$ positions of star particles in the cluster. We calculate the cluster velocity ($v_x, v_y, v_z$) in the same way and in the following results and analysis we use the projected x-y velocity magnitude.

For more information regarding our simulation setup, we refer the reader to \citep{Koletic_2026}. 

\subsection{Masking Out Spiral Arms}\label{sec:masking}
NGC 628 is best described as a log-polar spiral \citep{Querejeta_2021}. We use this definition of the spiral shape of NGC 628 and follow \citet{Querejeta_2021}'s technique to create a mask of the spiral arms in our simulation. As recent reviews highlight, spiral arms will shock the gas as they sweep through \citep{Sellwood_2022, Dobbs_Jinichi_2014} which may trigger star and cluster formation within the dense gas \citep{Dobbs_2022}. It follows that the youngest star clusters would most closely follow the spiral arm structure \citep{lapeer_2026}. Therefore, for the purposes of identifying the spiral arms in our own simulations, we investigate only the youngest star particles in each output.

\begin{figure}
    \centering
    \includegraphics[width=1\linewidth]{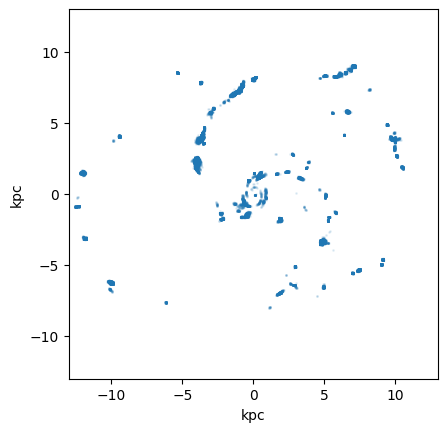}
    \caption{A plot of star particles aged 0-10 Myr after the galaxy has evolved for 327 Myr.}
    \label{fig:star_particles}
\end{figure}

Figure \ref{fig:star_particles} shows star particles in blue aged 0-10 Myr in a snapshot taken at 327 Myr of galaxy evolution time. Most new stars are forming in tight clumps within the arms stretching above and below the center of the galaxy, extending to about 7 kpc on either side. The outer ring is an effect of the initial conditions. We only use the star particles formed within the arms.

Next, we apply a coordinate transform to plot the star particles in log-polar space, defined by $\theta$ and $\rho$. The coordinate transform between Cartesian and log-polar is as follows: 

\begin{equation}\rho = \textnormal{ln}(\sqrt{x^2 + y^2})\end{equation}
\begin{equation}\theta = \textnormal{arctan}\left(\frac{y}{x}\right)\end{equation}

\noindent
In this space, the spiral arms become straight lines and can be fit by a linear model. 

\begin{figure}
    \centering
    \includegraphics[width=1\linewidth]{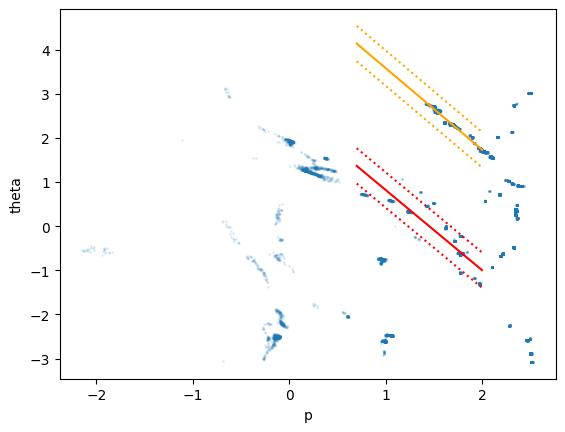}
    \caption{A log-polar co-ordinate transform plot of star particles aged 0-10 Myr after the galaxy has evolved for 327 Myr. The red and orange solid lines trace the centers spiral arms (now straight in this co-ordinate transformation) while the dotted lines show the width of the arms.}
    \label{fig:log_polar_scatter}
\end{figure}

Figure \ref{fig:log_polar_scatter} shows the star particle positions (blue) in log-polar coordinates. The arms lie between 1 and 2 in the $p$ coordinate and $-1$ to $3$ in $\theta$. The star particles outside of this region include those in the galactic center, inter-arm region, and outer ring. We determine the best fit to the spiral arm using the scipy function \texttt{curve\_fit}. The width of the arm, defined by the upper and lower bound, is chosen by eye so as to completely encompass the newly formed stars. 

In Figure \ref{fig:log_polar_scatter} arm 1 (arm 2) is fit by the red (orange) line, with the solid line tracing the spine of the arm and the dotted lines representing our upper and lower bounds. We then de-project the linear fits and are left with an expression that describes the shape of the spiral arms. Following the technique from \citet{Querejeta_2021}, we make a cut to the starting and ending azimuth of each arm by eye, ensuring we exclude both the galactic center and the outer ring. The masks of two arms are not necessarily symmetrical due projecting and de-projecting our cluster locations into log-polar coordinates. The log-polar co-ordinates are undefined at zero which makes it difficult to completely define the arm when it crosses from negative to positive. However, this does not majorly impact our masks. We note that we do not specifically select the galaxy center, rather we include it in our inter-arm region. 

For the purposes of our analysis we focus on clusters in the arm region because the motivation of this work is to exclusively look at clusters within the arms. Therefore, we do not make further distinctions between the center and inter-arm region. Furthermore, our other paper which makes use of the masks, (Pillsworth et al. submitted), analyzes the differences in filamentary structure between the arm and inter-arm region. Due to the poor resolution in the center, there is not much structure, and any filaments that do extend into the center are quite clearly long, kpc-scale filaments tracing the spiral arms (Pillsworth et al. submitted).  The outer ring, which is an artifact of the initial conditions, is removed by consequence of our choice of azimuthal cuts to our spiral arm mask.

We apply our mask to projections of different fields we have available such as gas density, magnetic field strength, temperature, pressure etc. In this paper we apply the mask to the gas density, star particle positions, and cluster center coordinates for stars of varying ages. 

\begin{figure}
    \centering
    \includegraphics[width=1\linewidth]{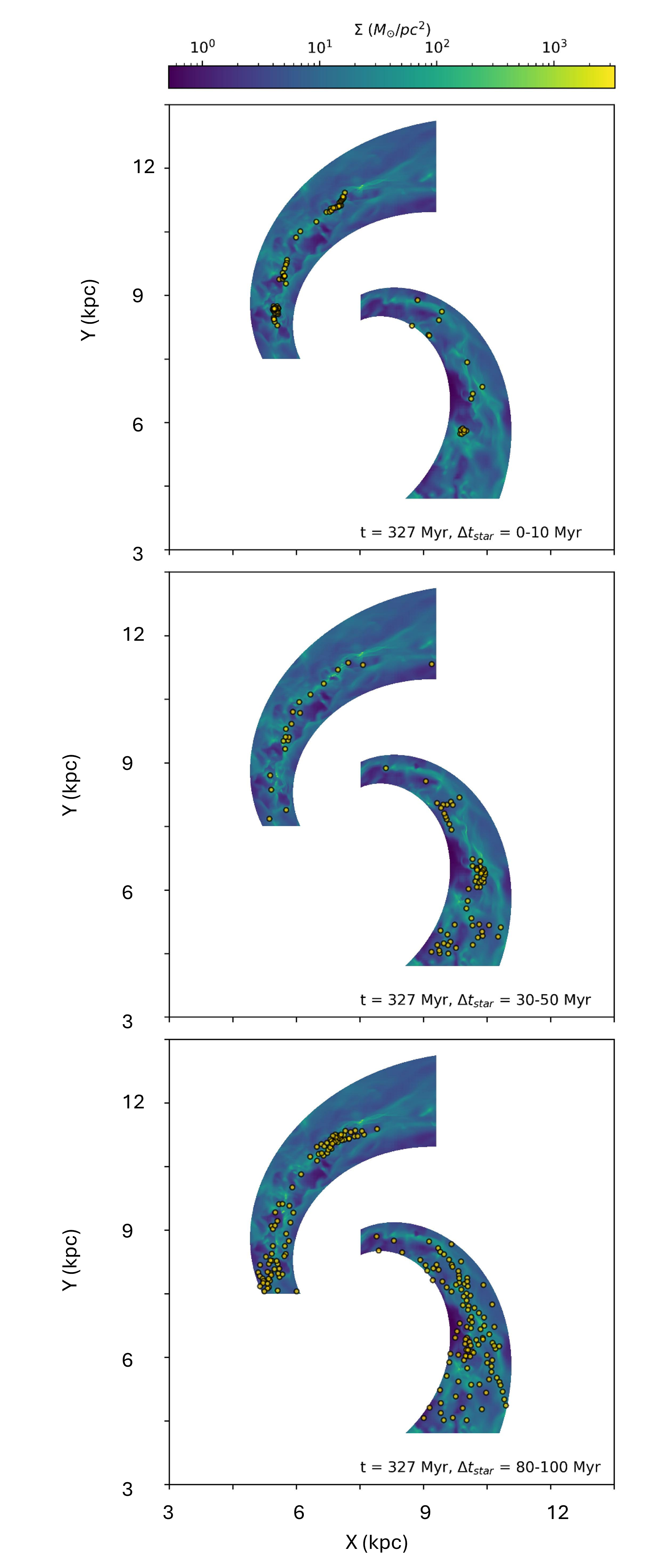}
    \caption{A three panel plot showing the mask applied to the projected gas density and star clusters at 327 Myr. The top plot shows the centers of star clusters in red aged 0-10 Myr, the middle 30-50 Myr, and the bottom 80-100 Myr.}
    \label{fig:triple_densitymask_clusters}
\end{figure}

Figure \ref{fig:triple_densitymask_clusters} shows the mask of the spiral arms applied to the projected gas density with the cluster center positions for clusters of three different age groups represented by black-outlined yellow circles. In this Figure we see that as clusters age, they become more randomly dispersed within the spiral arm. This observation is discussed in more detail in \S \ref{sec:TPCF}.

\subsection{Two Point Correlation Function}

The Two Point Correlation Function (TPCF) is one of the most commonly used methods for quantitatively measuring cluster distribution structure by determining the magnitude of clustering as a function of scale size \citep{lapeer_2026, Menon_2021,Grasha_2017, Grasha_2015}. This method, first defined by \citet{Peebles_1980} for cosmological applications, returns the probability of two clusters separated by a radius $r$ on different distance scales by comparing the data to a sample of randomly distributed points. The probability is given by the equation

\begin{equation}dP = n[1+\xi(r)] dV\end{equation} 

\noindent where $dV$ is the volume of space and $n$ is the number density of the spatially distributed clusters \citep{Calzetti_1989}. For a value $1+\xi(r) = 1$, the clusters are randomly distributed and thus the TPCF is flat. For clusters showing a hierarchical spatial distribution, the TPCF will follow a decreasing power-law trend and follow the form

\begin{equation}1+\xi(r) = Ar^{-\alpha}, \end{equation}

\noindent where A is a scale factor and $\alpha$ the power-law slope for hierarchical ordering \citep{Calzetti_1989}.

We use the python library \texttt{astroML} \citep{astroML} with the Landy-Szalay estimator \citep{Landy_Szalay_1993} to calculate the TPCF of the clusters and compare in \S \ref{sec:TPCF} with observations of cluster spacings in NGC 628 using this same method from \citet{lapeer_2026, Menon_2021, Grasha_2017, Grasha_2015}. We specifically use the function \texttt{bootstrap\_two\_point} from \texttt{astroML} which repeatedly resamples our star particle positions with replacement to calculate the error for each bin. Although observations generally use the angular TPCF, applying it to right ascension and declination measurements of clusters in NGC 628, \citet{lapeer_2026} relate their angular separation to a spatial separation on a scale of parsecs. The spatial resolution of their observations is limited by their furthest galaxy, NGC 628, and thus all data was smoothed to a resolution of 5 pc. This is directly comparable to our gas resolution of 4.58 pc, providing us with a very close comparison between observations and our own clusters. 

\section{A Verification of the Galactic Dynamics}\label{sec:Gal_dynamics}

In the initial conditions of our galaxy model, we include an old stellar population with a rotation curve ${v}_{rot} = 180 \,\textup{km}\textrm{s}^{-1}$ and a two-arm spiral structure that matches the observed rotation curve and morphology of NGC 628 \citep{aniyan_resolving_2018}. The circular angular rotation frequency is thus $\Omega_c = v_{rot}/R$. We initialize this rotation curve to match NGC 628 but we do not force an analytical gravitational potential to maintain the disk's initial dynamic conditions. Therefore, it is necessary to verify that the galaxy maintains the rotational velocity over its evolution. 

In our latest simulation run, we have evolved the galaxy to 850 Myr at a resolution of 4.58 pc. Preliminary analysis shows the arms breaking apart and reforming, with three periods of strong arm morphology we define as spiral arm epochs. From 180 to 460 Myr we see a strong two arm spiral pattern, the arms then break up, reemerging at around 560 Myr. 

\begin{figure*}
    \centering
    \includegraphics[width=1\linewidth]{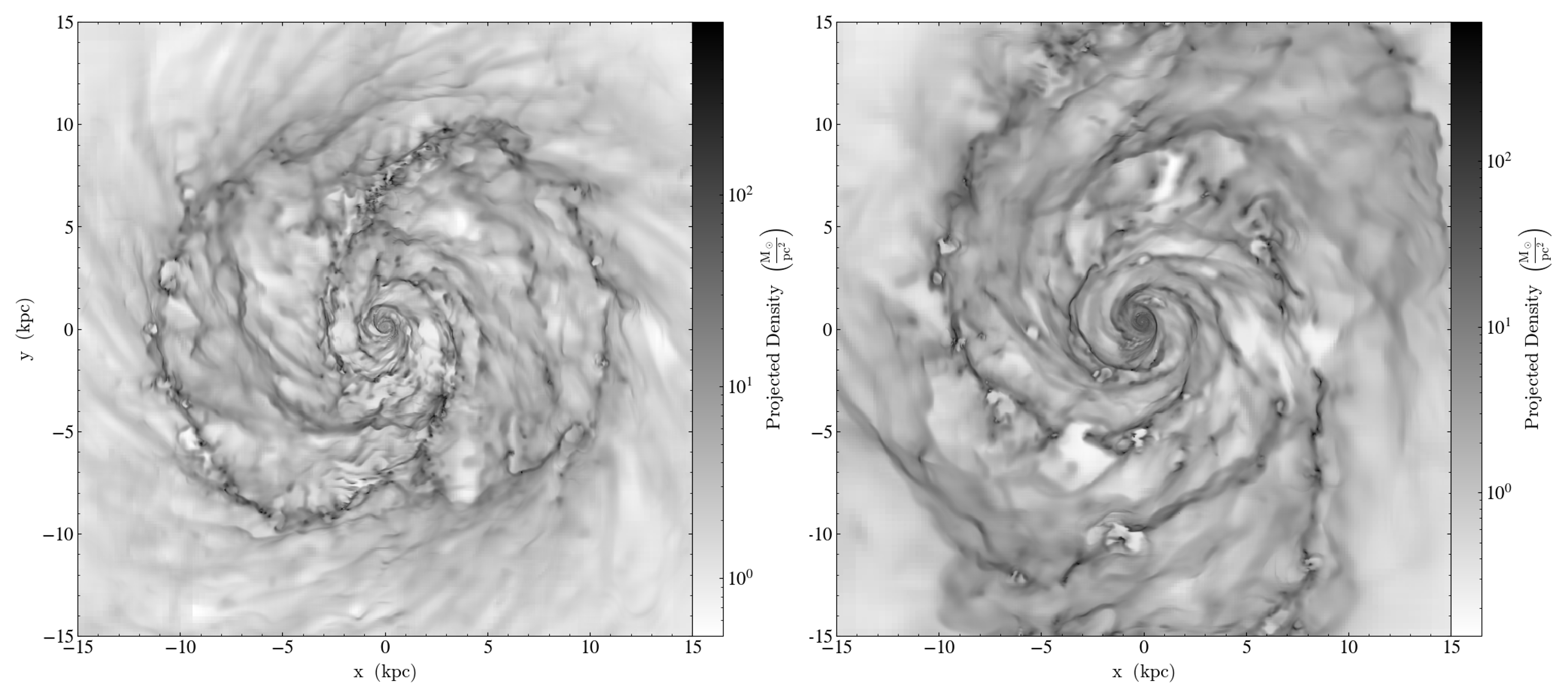}
    \caption{The left (right) plot shows a snapshot of the projected gas density at 327 (560) Myr.}
    \label{fig:327_560}
\end{figure*}

In Figure \ref{fig:327_560} we show two snapshots of the projected disk density at 327 and 560 Myr. The arms fall apart again around 720 Myr, reforming at 770 Myr. This behaviour supports the theory that spiral arms are not long lived, standing waves but transient features that are expected to dissipate and reemerge over time \citep{Dobbs_2022, Sellwood_2022, Sellwood_2014, Dobbs_Jinichi_2014, Sellwood_Binney_2002, Carlberg_1985, Sellwood_1984, Toomre_1981}. Furthermore, the different spiral arm epochs are likely to have different pattern speeds, with the pattern speed decreasing as the arms begin to fall apart. Our analysis in this work focuses only on data from our previous run \citep{Koletic_2026}, evolved to 327 Myr since the longer run is the focus of future work.

In the following subsections, we analyze the angular frequency of new stars in the arms, the pattern speed, and the co-rotation radius to determine if our dynamics are consistent with observations of NGC 628 and how well our initial dynamical conditions hold. We summarize our results in Table \ref{table:gal_properties}.

\subsection{Rotation Curve and Angular Frequency}
Stars, star clusters, gas and molecular clouds all orbit the galaxy following its rotation curve $V_c$. The spiral arms of a galaxy work to gather up dense material and serve as the sites for the formation of young stars and star clusters. These young star clusters are born in the shocked gas produced by supernovae and spiral waves \citep{Dobbs_Jinichi_2014,Elmegreen_2011, Roberts_1969}. In fact, young stars in both observations and simulations trace the spiral arms of a galaxy \citep{Renaud_2012, Elmegreen_2011, Bonnell_2006}. Therefore, to determine the behaviour of galactic motions, we can use young star clusters that are still coupled to their natal gas \citep{Lada_2003}. 

There are two angular frequencies of interest. The first is the angular frequency of stellar motions that track the galactic rotation curve because stars in the disk travel in circular orbits around the galactic center \citep{j_binney_galactic_1987}. The second is the pattern speed of the spiral arms rotating through the galaxy. 

The angular frequency ($\Omega_{a}$) of a material element $a$ is calculated using the $(x, y)$ position and velocity of that element through

\begin{equation}\Omega_{a} = \frac{xv_y - yv_x}{x^2 + y^2} = \frac{v_t}{R},\end{equation}

\noindent
where $v_t$ is the tangential velocity and $R = (x^2+y^2)^{1/2}$ the galactocentric radius \citep{Pfenniger_2023}. While the bulk motion of the stars will generally follow the similar equation, $\Omega_c = V_c/R$, there is a dispersion because each star will not orbit with exactly the same speed.

\begin{figure}
    \centering
    \includegraphics[width=1\linewidth]{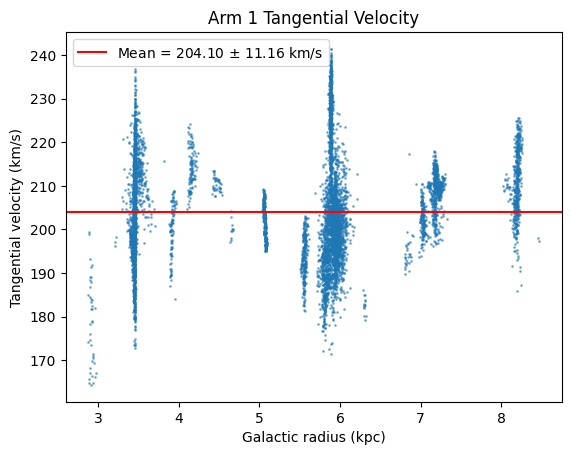}
    \caption{The tangential velocity of star particles constituting arm 1 of our simulated NGC 628 galaxy at 327 Myr.}
    \label{fig:ang_speed_1}
\end{figure}

\begin{figure}
    \centering
    \includegraphics[width=1\linewidth]{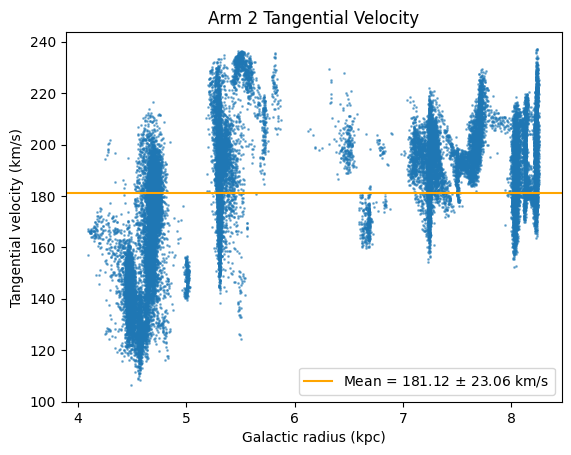}
    \caption{The tangential velocity of star particles constituting arm 2 of our simulated NGC 628 galaxy at 327 Myr.}
    \label{fig:ang_speed_2}
\end{figure}

\begin{figure}
    \centering
    \includegraphics[width=1\linewidth]{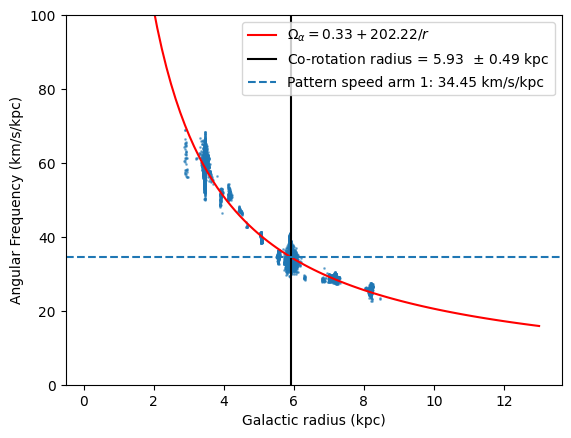}
    \caption{The angular frequencies of star particles in arm 1 of our simulated NGC 628 galaxy at 327 Myr. The red line shows our model fit. }
    \label{fig:pattern_speed_arm1}
\end{figure}

\begin{figure}
    \centering
    \includegraphics[width=1\linewidth]{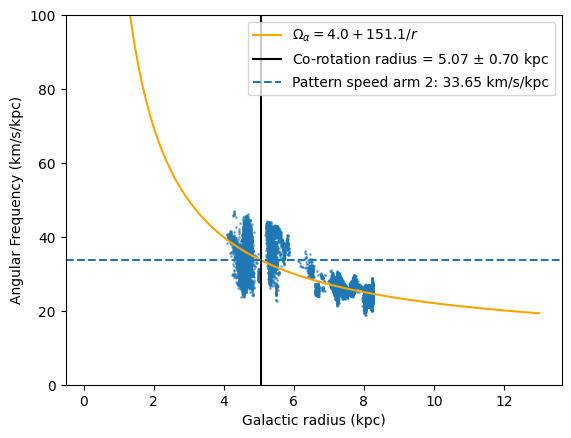}
    \caption{The angular frequencies of star particles in arm 2 of our simulated NGC 628 galaxy at 327 Myr. The orange line shows our model fit.}
    \label{fig:pattern_speed_arm2}
\end{figure}
We fit our data to a model of the angular frequency that varies as $r^{-1}$, as in \citet{Speights_2025}, with a scatter around this fit of about $\pm20\,\textrm{km}~\textrm{s}^{-1}~\textrm{kpc}^{-1}$, as shown in Figures \ref{fig:pattern_speed_arm1}, \ref{fig:pattern_speed_arm2}. We use the python package \texttt{curve\_fit}, applying the model $\Omega_{\beta} = \Omega_1 + \Omega_2/r$ where $\Omega_1$ and $\Omega_1$ are constants fit to the curve. We find that the best fit parameters for clusters in arms 1 and 2 follow the relation $\Omega_1 = 0.33$, $\Omega_2 = 202.22$; and $\Omega_1 = 3.98$, $\Omega_2 = 151.14$ respectively. 

To track the galactic rotation curve we use star particles formed within 0-10 Myr of a snapshot within our arm mask, using their $(x, y)$ positions and $(v_x, v_y)$ to calculate their tangential velocity and angular frequency. Plotting the tangential velocities of star particles within the arms (Figures \ref{fig:ang_speed_1}, \ref{fig:ang_speed_2}), we find a mean velocity in arm 1 (arm 2) of $204.1 \pm 11.6$ km/s ($181.12 \pm 23.06$ km/s). The sparse nature of the star particles forming in the clumps results in a spread of velocities consistent with young massive clusters \citep{Gieles_2010}. The mean values agree with each other within the uncertainty calculated from the standard deviation. More importantly, the mean velocity of arm 2 of $181.12 \pm 23.06$ km/s is in agreement with our initial velocity of $180 \pm 9$ km/s. The mean velocity of arm 1 is higher at $204.1 \pm 11.6$ km/s and is just short of our target $180 \pm 9$ km/s. 

In \S \ref{appA} we provide plots of the tangential velocity of star particles in both arms in three different frames at 278, 303, and 327 Myr for star particles aged 0-10 Myr and 30-50 Myr (Figures \ref{fig:Rotation_curve_extra_arm1} and \ref{fig:Rotation_curve_extra_arm2}). We find that in arm 1, the slightly older stars (30-50 Myr) have an average tangential velocity of $183.33 \pm 17.2$, in line with our rotation curve. We note that arm 1 still falls just outside the rotation curve uncertainty limits from observations. We do not find this slight discrepancy of concern because the velocity remains relatively steady over the galactic evolution from initialization (180 km/s) and between 278 to 327 Myr. The arm 2 average tangential velocities at these three extra frames is in agreement with the rotation curve. Therefore we can confidently say that our initial velocity is maintained, without imposing a potential to force the galaxy to mimic NGC 628's rotation curve throughout its evolution to 327 Myr.

\subsection{Pattern Speed}\label{sec:patsped}
In an inertial reference frame, the spiral pattern rotates at an angular frequency, $\Omega_p$, called the pattern speed \citep{j_binney_galactic_1987}. Operationally, the pattern appears as a density enhancement made up of stars, star clusters, and gas features \citep{Williams_Schinnerer_2021, Dobbs_Jinichi_2014, Sellwood_Binney_2002}. However, directly measuring a pattern speed in extragalactic observations is difficult due to the lack of dynamical information. In these efforts, the pattern speed is estimated from the change in angular position of the density enhancement rather than the angular frequencies of the stars themselves. One of the most popular observational methods for determining pattern speed is the Tremain-Weinberg (TW) method \citep{Williams_Schinnerer_2021, Tremaine_1984}. The TW method does not require model fitting, operating under the assumption that luminosity density tracers obey a continuity equation, allowing an observer to determine the pattern speed from surface brightness and velocity measurements from HI data directly \citep{Tremaine_1984}. 

Simulations, on the other hand, have the benefit of tracking the density enhancement directly through multiple frames and over hundreds of Myr. We calculate the pattern speed by first defining a list of 10 discrete radii from 2 to 6 kpc, between which the spiral arms are mainly defined between 185-283 Myr. For later time frames between 308-327 Myr we define the arms between radii 3 to 8 kpc because the galaxy expands as it evolves. We apply our linear fit, calculated from the young stars as outlined in \S \ref{sec:masking}, to the log-polar transformed radii. The young stars trace the peak of the density enhancement in the arms. Applying this method to multiple frames, we can calculate the change in the theta coordinate defining the arms at each radius. We then convert the angle into an arc length which describes the angular arc the arm travels at a particular radius. We divide by the time elapsed between the snapshots which gives us a speed that we convert from kpc/Myr to  km/s. Finally, we divide by the radius in kpc to determine the pattern speed of the arm in units of km/s/kpc. 

Because each arm is fit individually (see Figure \ref{fig:log_polar_scatter}), the slope of the same arm is not necessarily identical between frames. Furthermore, each arm can have a different slope within the same frame. Therefore, the pattern speed changes with radius since different sections of the arm will move more than others. We find this trend generally depends on radius. We also find different pattern speeds for each arm, and pattern speeds that change over time. 

\begin{figure}
    \centering
    \includegraphics[width=1\linewidth]{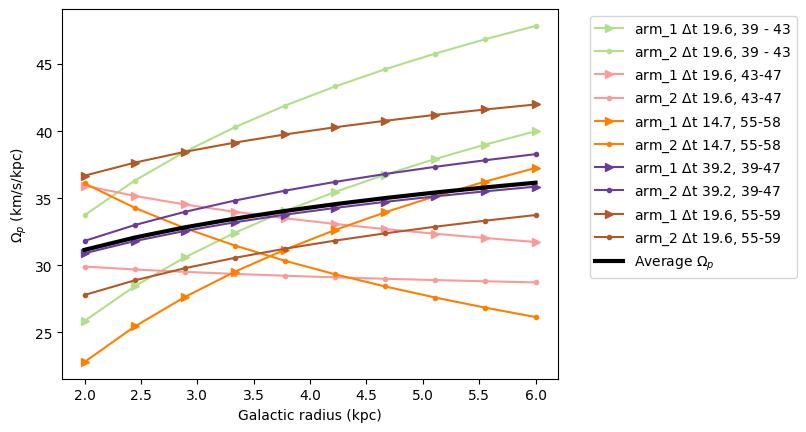}
    \caption{The pattern speed as a function of radius calculated using frames from 185-283 Myr. Lines of the same colour represent pattern speeds calculated over the same duration, where a triangle (circle) represents arm 1 (arm 2). The legend labels state the arm, the time duration the pattern speed is calculated over, and the corresponding frame numbers.}
    \label{fig:pat_sped_early}
\end{figure}

\begin{figure}
    \centering
    \includegraphics[width=1\linewidth]{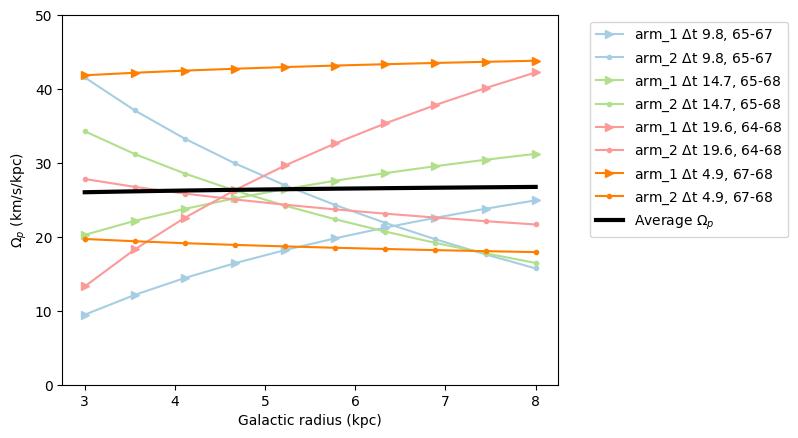}
    \caption{The pattern speed as a function of radius calculated using frames from 308-327 Myr. Lines of the same colour represent pattern speeds calculated over the same duration, where a triangle (circle) represents arm 1 (arm 2). The legend labels state the arm, the time duration the pattern speed is calculated over, and the corresponding frame numbers.}
    \label{fig:pat_sped_late}
\end{figure}

Table \ref{table:Patsped} catalogues our pattern speed values, averaged over radius for each arm calculated between different frames. Figures \ref{fig:pat_sped_early} and \ref{fig:pat_sped_late} show how our pattern speeds change over radius. We find that measuring the pattern speed over more frames (20-40 Myr) is more accurate, so the time period in which we have more frames (185-283 Myr) gives us a more accurate value. We calculate the pattern speed over two different time slices because from 185-283 Myr the arms are better defined between 2 - 6 kpc, whereas they are located between 3 - 8 kpc from about 308 Myr on.

To get a single value, we average over each arm, time, and radius. We find an overall pattern speed of 34.05 $\pm 3.88$ km/s/kpc tracking the arms between 185-283 Myr. Between 308-327 Myr we find a slower pattern speed of 26.45 $\pm 7.26$ km/s/kpc. 
%These do agree with each other within the error, we instead interpret this to be evidence that the spiral pattern is slowing down as the spiral arms approach the end of the first spiral epoch at 460 Myr.
\citet{abdeen_2020} calculate the pattern speed as the angular frequency at the co-rotation radius, finding a pattern speed of $33.51\pm10.65\,\textrm{km} \textrm{s}^{-1}\textrm{kpc}^{-1}$. The authors \citet{Williams_Schinnerer_2021} calculate a pattern speed for NGC 628 of $31.1 ^{+4.0}_{-2.9}$ km/s/kpc from PHANGS-MUSE and PHANGS-ALMA data using the TW method. Both of these values are closest to our calculation of the pattern speed between 185-283 Myr (34.05 $\pm 3.88$ km/s/kpc) but agree with both of our values within the uncertainty. 

\begin{table*}[ht]
\caption{Radially Averaged Pattern Speeds}
\label{table:Patsped}
\begin{tblr}{
  @{}cccX[c,valign=b]X[c,valign=b]X[c,valign=b]@{}
}
\hline
\hline
 Arm &
 Pattern speed (km/s/kpc)&
 Starting time (Myr) &
 $\Delta t$ (Myr)&
 Radial extent (kpc)\\
\hline
 1 &  34.05 & 185 & 19.6 & 2-6\\
 2 &  41.91 & 185 & 19.6 & 2-6\\
 1 &  33.50 & 205 & 19.6 & 2-6\\
 2 &  29.21 & 205 & 19.6 & 2-6\\
 1 &  31.17 & 264 & 14.7 & 2-6\\
 2 &  30.32 & 264 & 14.7 & 2-6\\
 1 &  33.77 & 185 & 39.2 & 2-6\\
 2 &  35.56 & 185 & 39.2 & 2-6\\
 1 &  39.76 & 264 & 19.6 & 2-6\\
 2 &  31.23 & 264 & 19.6 & 2-6\\
\hline
Arm 1 Mean: & 34.45 $\pm$ 2.84\\
Arm 2 Mean: & 33.65 $\pm$ 4.66\\
\hline
 1 &  18.31 & 313 & 9.8  & 3-8\\
 2 &  26.81 & 313 & 9.8 & 3-8\\
 1 &  26.54 & 313 & 14.7 & 3-8\\
 2 &  24.11 & 313 & 14.7 & 3-8\\
 1 &  29.84 & 308 & 19.6 & 3-8\\
 2 &  24.31 & 308 & 19.6 & 3-8\\
 1 &  42.99 & 322 & 4.9 & 3-8\\
 2 &  18.70 & 322 & 4.9 & 3-8\\
\hline
Arm 1 Mean: & 29.42 $\pm$ 8.89\\
Arm 2 Mean: & 23.48 $\pm$ 2.96\\
\hline
\end{tblr}
\end{table*}

The radius in the disk at which the velocities of stars match the pattern speed of the arms is the co-rotation radius \citep{j_binney_galactic_1987}. At this radius, the stars are moving at the same velocity as the arms, inside of this radius all features are moving faster than the arms whereas all features outside it move slower. In Figures \ref{fig:pattern_speed_arm1}, \ref{fig:pattern_speed_arm2}) we plot a blue dotted line on our angular frequency plots to represent the pattern speed of each arm. In arm 1 (arm 2), we find a co-rotation radius of $5.93 \pm 0.49$ kpc ($ 5.07 \pm 0.70$ kpc). \citet{abdeen_2020} find the co-rotation radius of NGC 628 at $4.50\pm0.68\,\textrm{kpc}$ which is the point where the spiral arms overlap as imaged in different wavelengths. This matches the average value from the literature of  $4\pm2\,\textrm{kpc}$ (summarized by \citet{Scarano_2013} as cited by \citet{abdeen_2020}). The average observed value $4\pm2\,\textrm{kpc}$ agrees with both our measurements of the co-rotation radius within the uncertainty while the co-rotation radius from \citet{abdeen_2020} is about 1.7$\sigma$ away from our value.

\begin{table*}[htbp]
  \centering

  \caption{Comparison to Observations of NGC 628 Galactic Properties.}\label{table:gal_properties}
  \begin{tabular}{c | ccc | c | c }
    \hline\hline
     Galactic Property & \multicolumn{3}{c|}{Our Simulation} & Observations & $\sigma $ Offset$^\textrm{ f}$ \\
    
     & Arm 1 & Arm 2 & Average & & \\
    \hline
    Rotation Curve (km/s) & $204.10 \pm 11.16$ & $181.12\pm23.06$ & $192.61\pm 12.81$ & $180\pm9^\textrm{ a}$ & 0.81 \\
    Pattern Speed (km/s/kpc) & $34.45\pm2.84$ & $33.65\pm4.66$ & $34.05\pm3.88$ &$33.51 \pm 10.65^\textrm{ b}$ & 0.048\\
    & & & & $31.1^{{+4.0}^\textrm{ c}}_{-2.9}$ & 0.56\\
    Co-Rotation Radius (kpc)& $5.93\pm0.49$ & $5.07\pm0.7$ & $5.50\pm0.43$ & $4.50\pm0.68^\textrm{ d}$ & 1.24\\
    & & & & $4.6\pm2^\textrm{ e}$ & 0.44 \\
    \hline
  \end{tabular}
  
\begin{tablenotes}
        \small
        \item[a] $^\textrm{a }$Rotation curve from \citet{aniyan_resolving_2018}.
        \item[b] $^\textrm{b }$Pattern speed from \citet{abdeen_2020} (calculated using co-rotation radius).
        \item[c] $^\textrm{c }$Pattern speed from \citet{Williams_Schinnerer_2021} (calculated using TW method).
        \item[d] $^\textrm{d }$Co-rotation radius from \citet{abdeen_2020}.
        \item[e] $^\textrm{e }$Average co-rotation radius summarized by \citet{Scarano_2013} as cited by \citet{abdeen_2020}.
        \item[e] $^\textrm{f }$ Number of $\sigma$'s our average simulated values are from the observed values.
\end{tablenotes}
\end{table*}

\section{Results}\label{sec:results2}
We showed in the previous section that our galactic simulations are consistent with many important observed properties of the spiral waves in NGC 628. This is important because the magnitude of the spiral wave shocks in the ISM are important for setting gas properties and hence cluster formation in the arms. We present our results on cluster formation within them. We first discuss the surface gas density profiles then relate cluster motions to the gas within and associated with the arms. We discuss their velocities in the context of the spiral arm and how it relates to the gas velocity. Lastly, we examine the probability of cluster-cluster separations on different spatial scales. 

\subsection{Gas Surface Density Profile}
We initialize our galaxy with a gas mass matching observations of NGC 628 of ${M}_{gas}$ $ = 1.1 \times 10^{10} \textup{ M}_{\odot}$ \citep{kahre_extinction_2018}, as discussed in our methods. As the galaxy evolves, this gas is forced into the arms where it forms dense filaments out of which star clusters are born. To confirm that the gas densities of the disk in equilibrium match observations, we compare the projected gas density map and the radial surface density profile to observations of average galactic gas densities and NGC 628's surface density profile.

\begin{figure*}
    \centering
    \includegraphics[width=1\linewidth]{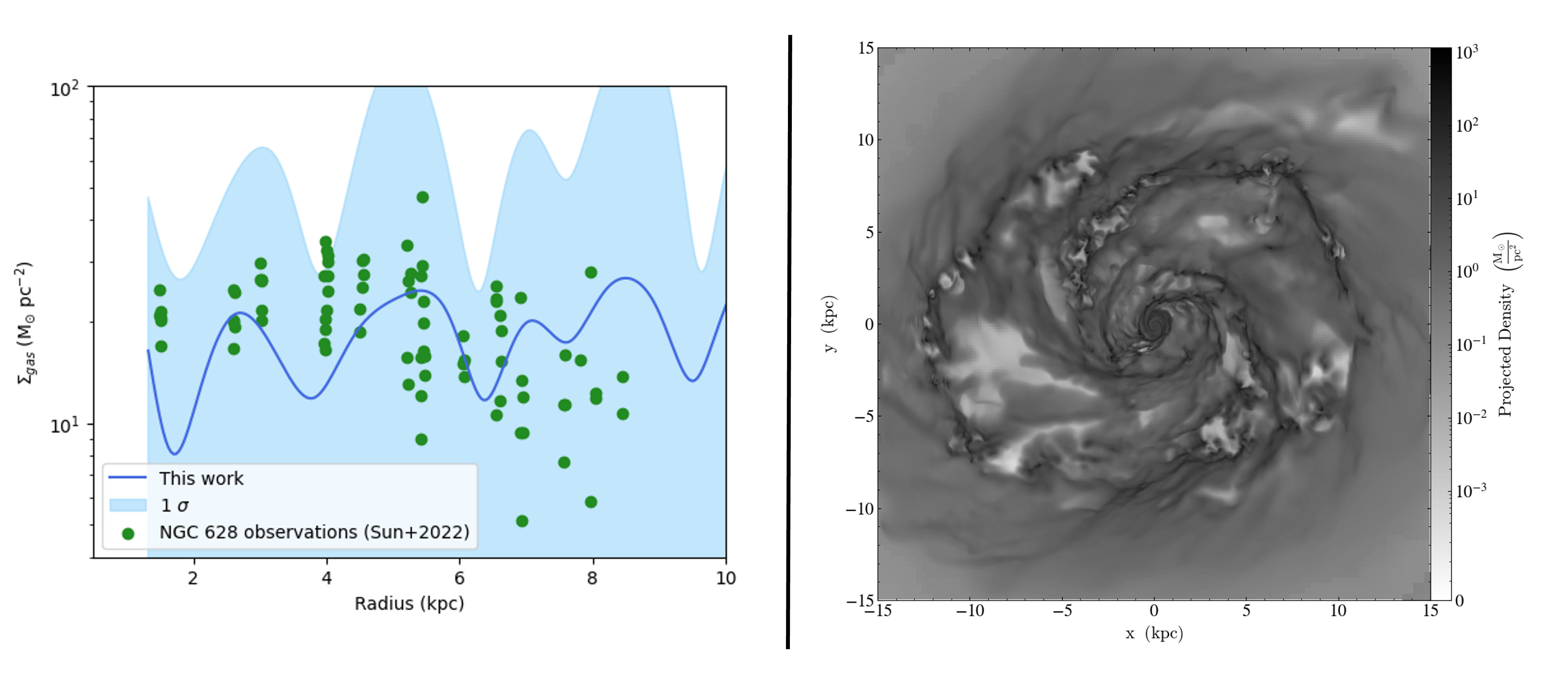}
    \caption{The left plot shows the surface density of NGC 628 as a function of radius for our simulation (solid blue line) and from observations (green points) of atomic and molecular gas data from the PHANGS - ALMA survey \citep{Sun__2022}. The shaded blue region represents our $1\sigma$ standard deviation. The right plot is the projected gas surface density in $\textrm{M}_{\odot} \,\textrm{pc}^{-2}$}
    \label{fig:surf_dens}
\end{figure*}

In Figure \ref{fig:surf_dens}, we present the gas surface density profile and the accompanying column density of our galaxy. As shown in the right panel, the disk has a maximum column density of $\sim 10^3 ~\textrm{M}_{\odot} \,\textrm{pc}^{-2}$ where the arms gather gas into dense regions. The inter-arm region has densities on the order of $10-100 \textrm{M}_{\odot} \,\textrm{pc}^{-2}$. This range of density agrees with the average densities of galaxies, specifically from surface density maps of NGC 628 with densities of $\sim 10-20 \, \textrm{M}_{\odot} \,\textrm{pc}^{-2}$ in the inter-arm region and up to $\sim 100\, \textrm{M}_{\odot} \,\textrm{pc}^{-2}$ in the arms \citep{zhou2025examinationlargescalegalacticeffects}. It also agrees with data from the Milky Way, which has a total surface gas density of $13.7 \pm 1.6 \textrm{M}_{\odot} \,\textrm{pc}^{-2}$ in the solar neighbourhood \citep{McKee_2015}. The radial density profile of NGC 628 lies between 10-100 $\textrm{M}_{\odot} \,\textrm{pc}^{-2}$ \citep{vandergiessen_2024}.

In the left panel of Figure \ref{fig:surf_dens} we plot the average surface density as a function of radius of our galaxy as the solid blue line, with the $1 \sigma$ standard deviation as the blue shaded region. The green points represent the radially binned, average observed surface density of atomic and molecular gas in NGC 628 from the PHANGS-ALMA survey \citep{Sun__2022}. Our average gas surface density matches well with the observations, putting our galactic disk further in line with NGC 628. However, we note that our own average densities can skew lower because we do not use any distinction between types of gas and, given these are simulations, are not limited to emission from gas tracers.

\subsection{Cluster Velocities}

\begin{figure*}
    \centering
    \includegraphics[width=1\linewidth]{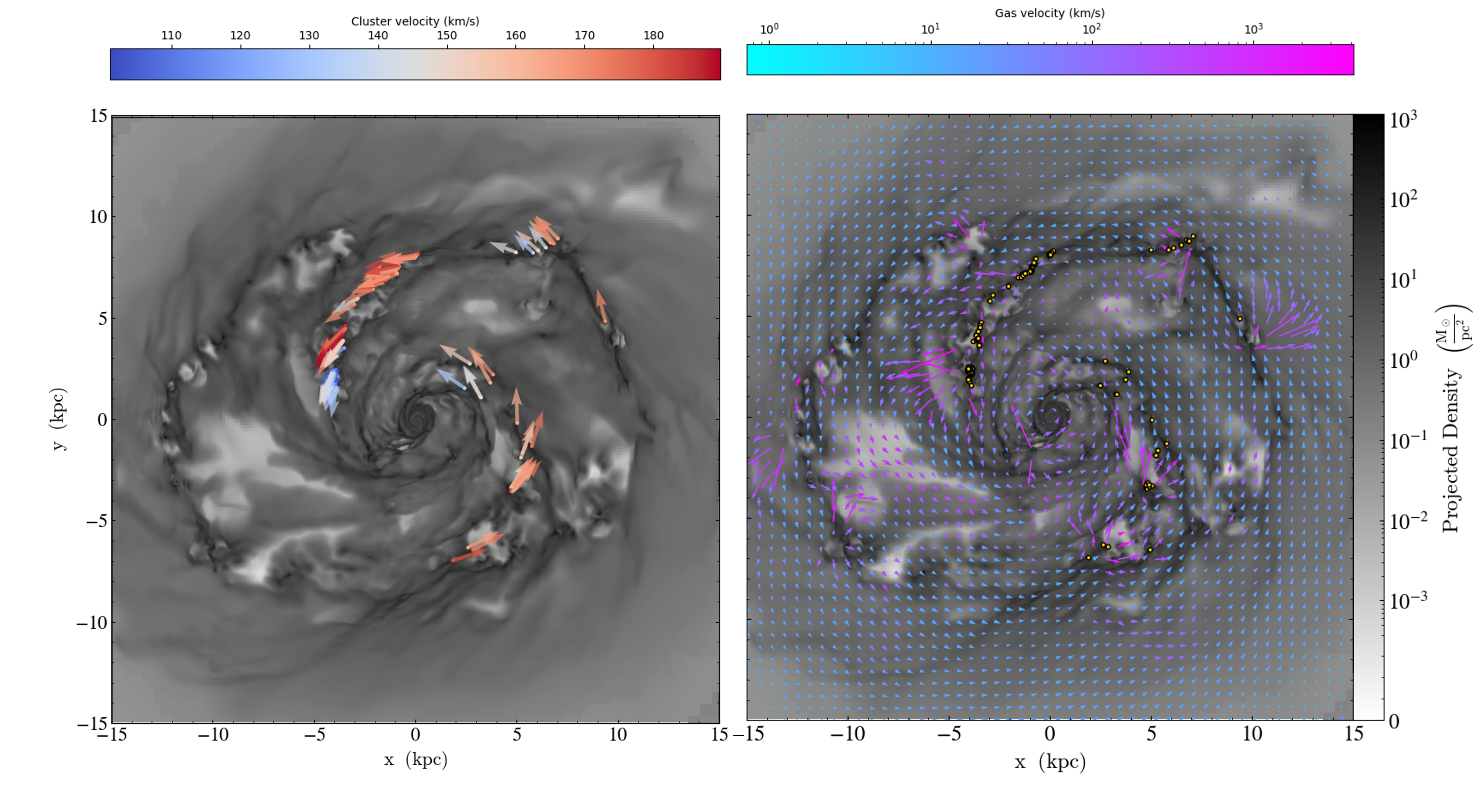}
    \caption{In both plots the background shows the projected gas density in a black and white colour map in $\textrm{M}_{\odot} \,\textrm{pc}^{-2}$. The left plot shows the cluster centers coloured by their velocity magnitudes with arrows representing their orientations. The right plot shows a quiver map visualizing the projected gas velocities with the cluster centers overlaid in yellow.}
    \label{fig:three_panel}
\end{figure*}

Figure \ref{fig:three_panel} shows two face-on snapshots of the projected gas density at 327 Myr overlaid with cluster and gas information. The left plot shows the cluster centers coloured by the magnitude of their velocity with an arrow pointing in their projected direction of travel. We see that most clusters are moving at an angle slightly offset from the tangent to the arms, with some directly aligned, following the gas as it is funnelled towards the center of the galaxy. Comparing this to the gas velocity quivers in the right panel, we see that both clusters and gas flow into the galactic center along the arms. The gas velocities corresponding to the diffuse gas inside superbubbles  blown out by supernovae are much larger, on scales of $10^3\,\textrm{kms}^{-1}$. This value of $\sim 10^3\,\textrm{kms}^{-1}$ is in agreement with observed interior superbubble velocities \citep{Kim_Ostriker_Raileanu_2017}. 

By visual inspection, it appears that many bubbles expand away from the arms, but sufficiently large bubbles no longer show this outward expansion and have been deformed by the rotation in the disk. In particularly small bubbles, we can also see some trace of the arms imposing a net motion on the bubble such that it too appears to flow along the arm. The clusters themselves have velocities ranging from 100-$190 \,\textrm{kms}^{-1}$. If we compare this with the gas velocities along the arms in the right panel, we see that the gas directly along the arms, in line with clusters but not in superbubbles, have velocities in the range of 100-$200 \,\textrm{kms}^{-1}$, the same as the clusters.

\subsection{Simulated Cluster TPCF}\label{sec:TPCF}

\begin{figure*}
    \centering
    \includegraphics[width=1\linewidth]{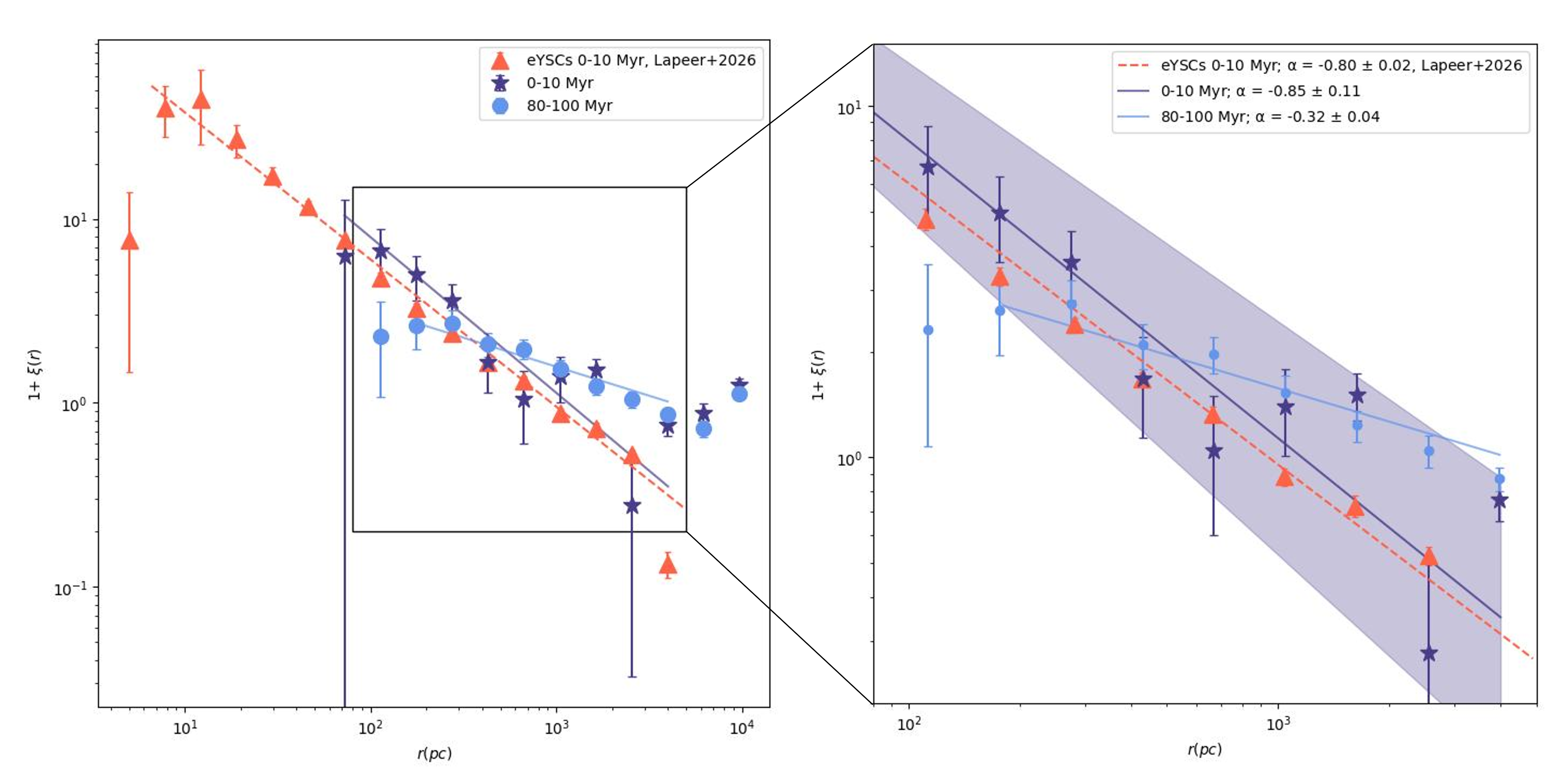}
    \caption{The TPCFs of star clusters. The dark blue stars (0-10 Myr) and light blue circles (80-100 Myr) are the TPCF's from our simulated clusters while the orange triangles are the TPCF of observed NGC 628 eYSCs (0-10 Myr) from \citet{lapeer_2026}. The right plot shows an enlarged portion of the left plot for the distance scale range our data overlaps with observations.}
    \label{fig:TCPF_inset}
\end{figure*}

In Figure \ref{fig:TCPF_inset} we present a comparison of our simulated cluster two point correlation function (TPCF) with the JWST data from \citet{lapeer_2026}. We find that our simulated eYSCs (purple stars) have the highest probability of being spatially separated by a distance of $113$ pc, with a $1+\xi(r)$ of $6.70 \pm 2.10 $, while the probability of separation at 176 pc is $4.95 \pm 1.35 $ (Figure \ref{fig:TCPF_inset}). The TPCF follows a decreasing power-law with a slope of $-0.85\pm 0.11$ from physical separations of 100 to 2500 pc, indicating a clear hierarchical structure in the separations of clusters over increasing distance scales. We calculated the fit and error using the \texttt{curve\_fit} function from \texttt{scipy} which takes our x and y binned values as well as the error on the y-data which was calculated via bootstrap within the \texttt{astroml} TPCF function. We chose the same bin spacings as \citet{lapeer_2026} (using their spatial rather than angular bins) to better compare to observations. On scales above $\sim2500$ pc our points have a positive slope, meaning the probability that the eYSCs are spatially correlated increases hierarchically. The older YSCs with ages 80-100 Myr show a shallower power-law slope of $-0.32 \pm 0.04$. Therefore, older YSCs are more randomly distributed throughout the galaxy. We see this same turning point in the older YSCs in addition to the eYSCs, both at approximately 2500 pc.

\citet{lapeer_2026} calculate the TPCF for observed eYSCs aged 0-10 Myr in NGC 628, along with 3 other galaxies, at a resolution of 5 pc which is directly comparable to the resolution of our simulations. We find that for spatial separations where our data overlaps with \citet{lapeer_2026} (from about 100 pc to 2000 pc), our slopes agree. To compare our power-law with the observations, we applied our method of determining the slope using \texttt{curve\_fit} to the data from \citet{lapeer_2026}. We do not have data for spatial separations below $ \sim 75 $ pc, due to the fact that our clusters are composed of star particles with a mass resolution of $310 \textup{ M}_{\odot}$. As a result, our clusters are more massive ($10^3 -10^6 \textrm{M}_{\odot}$) than star clusters from \citet{lapeer_2026} (majority of masses: $\sim 10^2 -10^4 \textrm{M}_{\odot}$) and we are therefore only probing the largest clusters. For more information on the mass distribution of our cluster population, we refer the reader to \citet{Koletic_2026}.

Our older YSCs (80-100 Myr), represented as blue circles, follow the same trend as reported in \citet{lapeer_2026}, with a shallower power-law slope. A shallower slope implies that as clusters age, they become more randomly distributed throughout the galactic disk. The increasing randomness of the cluster distribution is also visually apparent in Figure \ref{fig:triple_densitymask_clusters}. The top panel shows cluster centers with ages 0-10 Myr. These appear to be tightly constrained to the spine of the arm, where the densest gas is located. The middle plot shows older clusters, aged 30-50 Myr, which have started to drift away from the spine of the arm. In the bottom plot, the distribution is even more random, with clusters aged 80-100 Myr dispersed throughout the width of the mask in which we define the arm rather than close to the arm's spine. 

Using the clustering tool, HDBSCAN, we identify a total of 99 clusters aged 0-10 Myr and 219 aged 80-100 Myr. Because we have more than double the number of clusters for our later age bin, our error bars on the correlation probability are generally smaller in Figure \ref{fig:TCPF_inset}.

\section{Discussion}\label{sec:discussion2}

\subsection{Spiral Arms and Shocks}

\begin{figure}
    \centering
    \includegraphics[width=1\linewidth]{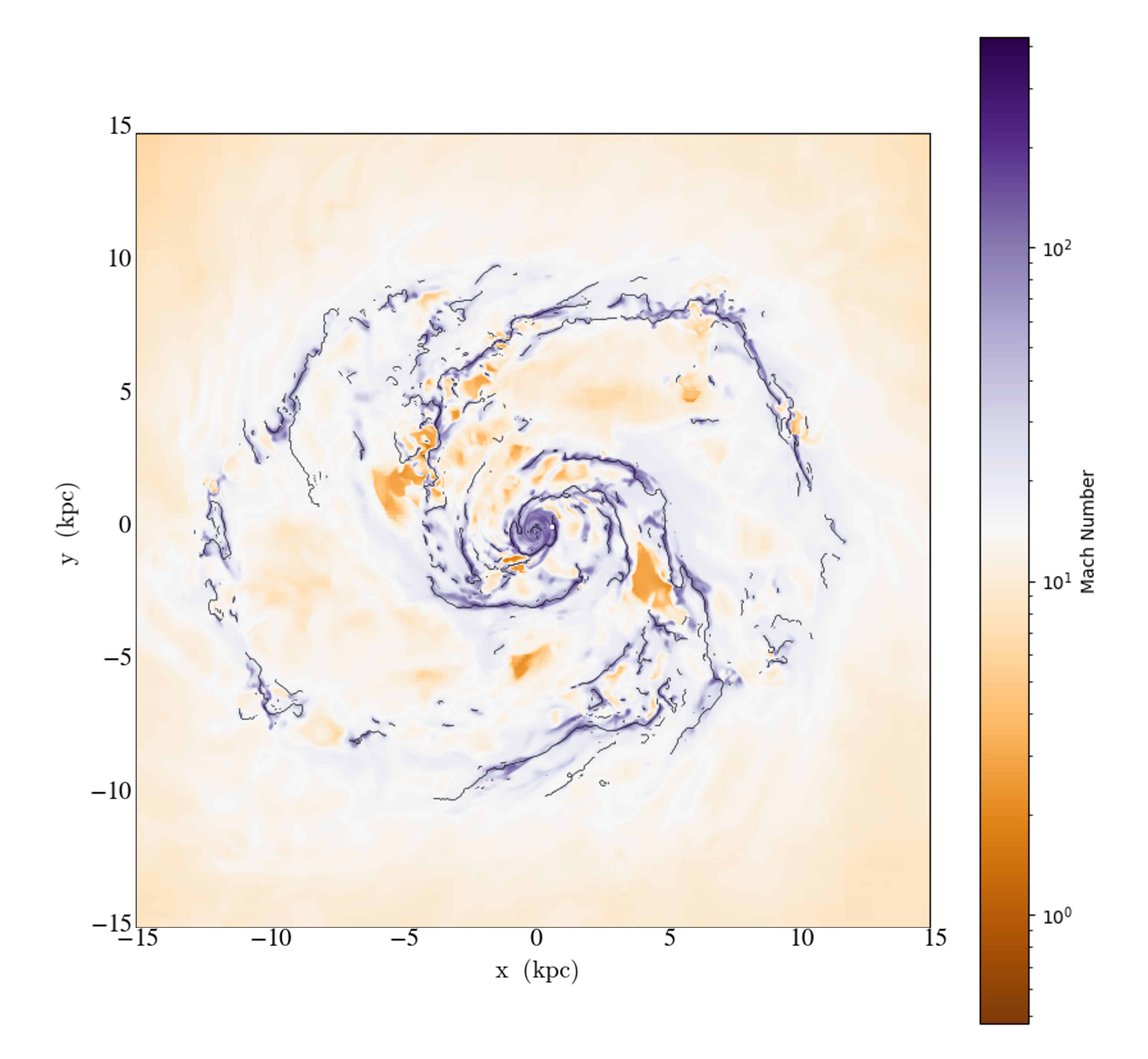}
    \caption{A projection plot of the Mach number $\mathcal{M}= v/c_s$ of gas in the ISM of our NGC 628-like simulation, calculated using the ratio of velocity magnitude and sound speed. The black lines are filaments identified in our simulation in our previous paper: \citet{Koletic_2026}.}
    \label{fig:mach}
\end{figure}

We have previously noted that the spiral pattern has been discussed in different contexts, including transient spirals \citep{Dobbs_2022, Baba_2016} and a series of overlapping instabilities that create a large-scale structure \citep{Sellwood_2022, Sellwood_2014}. Such arms drive a shock wave through the ISM at a speed $v_{sh}$ that depends on the difference between the rotation speed of the gas and the speed of the arm on the disk; $v_{sh} = v_{arm} - v_{orbit}$. The speed of the arm is then $v_{arm} = v_{orbit} + \Omega_p r$, such that the shock speed is the pattern speed. 

From observations of the inter-arm region of NGC 628, typical speeds are 15-50 km/s \citep{Barnes_2023} and around 30 km/s in the local ISM \citep{Mostafavi_2022}. 
Sound speeds in the local molecular-phase ISM are $\le1$ km s$^{-1}$ and turbulent velocity dispersions around 8-12 km s$^{-1}$ \citep{Pillsworth_Pudritz_2024, Klessen_glover_2016}. In contrast, young supernova bubbles expand at hundreds of km/s, such that their walls are highly supersonic shock fronts expanding through the ISM.  Spiral arms have pattern speeds of the order $\sim30$ km/s which will also drive shocks throughout the ISM. Where both supernovae and spiral arms occur, the average Mach number will be driven higher, creating highly supersonic areas in the disk. These areas will also be where the majority of filaments form.

In Figure \ref{fig:mach}, we present a gas density-weighted projection map of the Mach numbers of the ISM gas based on the local sound speeds of the gas:  $ \mathcal{M}=v/c_s $. The highest Mach numbers occur in the arms, reaching up to $\sim 500$, with the superbubble voids the only locations where the gas is subsonic ($\mathcal{M} < 1$) with $\mathcal{M} \sim 0.1$. For inter-arm sound speeds of $\sim 10$ km/s, the pattern speed of 30 km/s/kpc (resulting in an actual speed of 30-270 km/s for radii 1-7 kpc) is not a strong enough shock to be solely responsible for Mach numbers corresponding to 500. Therefore, the supernovae associated with new star clusters must also be a significant contributor of the supersonic shocks.

We note that the Mach number map aligns closely with the filaments (black lines) from our filament data in \citet{Koletic_2026}, identified using FilFinder \citep{koch_filament_2015}. Applying our filament mask from \citet{Koletic_2026}, the average Mach number directly aligning with filaments is $62 \pm34$, with an average of $16 \pm7$ outside the filaments. The global average Mach number in the galaxy is $19\pm14$. Therefore, the higher than average Mach number in the filaments aligns with the picture that filaments form through intersecting shock fronts. 

In the upper arm specifically, there are very high Mach numbers along superbubble walls directly in line with filaments, as well as the location of newly formed star clusters (see Figure \ref{fig:three_panel}). Of particular interest is the long, kpc length filament associated with a Mach number of $\sim100$ about 2 kpc directly below the galactic center. In this segment of the spiral arm, the Mach number appears to demonstrate peaks at constant spacing. However, if we look at our star cluster center map, no new star clusters have yet formed in this region. Due to its association with a filament, this may be a filament about to fragment into star clusters. 

Our Mach number map nicely shows that spiral arms as well as supernovae shocks drive gas into dense filaments in which star clusters may form. The resulting supernovae-driven superbubbles then have further affect on the spiral arm structure. Further analysis on the differences between shock types and the analysis of shock formed filaments is beyond of the scope of this paper.

\subsection{Gas and Cluster Kinematics}
Figure \ref{fig:three_panel} reveals that the clusters have velocities ranging over 100-$190\,\textrm{km}\textrm{s}^{-1}$. This matches the gas velocity along the arms where the clusters are located on the order of 100-$200 \,\textrm{km}\textrm{s}^{-1}$. The clusters, spatially correlated with the arms, move at the same speed as them. This indicates that the randomization of cluster spatial distribution, which we discuss in more detail in \S \ref{sec:Discuss_Cluster_spacing}, is driven largely by the spiral arm motions. Future work will look at the kinematics of individual fragmenting filaments to determine if the clusters inherit specific kinematic signatures. 

We see that some bubbles expand outward from the arms into the inter-arm region. This expansion is because bubbles will preferentially expand away from the densest gas, where the combination of spiral and supernovae shocks will allow faster velocities when they move through the less dense inter-arm region. This can be seen in Figure \ref{fig:three_panel} in the background gas density, where superbubbles are mainly located along the edges of the arm with the highest projected velocities generally directed away from the arm.

\subsection{Cluster Spacings}\label{sec:Discuss_Cluster_spacing}

We see from Figure \ref{fig:TCPF_inset} that our clusters are more likely to be separated by 113 pc.  However, if our spatial resolution was higher, we would have fewer massive clusters, extending our cluster mass distribution to masses on the order of a couple hundred solar masses. With this expanded mass distribution, we expect the hierarchical trend in the TPCF to continue down to smaller separations with higher $1+\xi(r)$ values following that of \citet{lapeer_2026}. We relate our separation results involving massive clusters to filament density peak spacings from observations and theory. While these spacings are generally from massive filaments, the spacings in observations are seen across a variety of scales and mass ranges and described by scale-free linear fragmentation theory.

The older clusters in Figure \ref{fig:TCPF_inset} follow a shallower power-law slope ($-0.32 \pm0.04$) compared to younger simulated clusters ($-0.85 \pm 0.11$) and observed eYSCs ($-0.80 \pm0.02$). The shallower slope implies that older clusters are more randomly distributed within the arms; this trend is also identified in observations of cluster spacings for clusters aged $100-300$ Myr \citep{lapeer_2026}. As clusters age, supernovae blow away the surrounding natal gas and the clusters become un-embedded. Turbulence, shear, and spiral arm effects work to redistribute the clusters throughout the galaxy, increasing their spatial randomization. 

\citet{zhao_filamentary_2024} determine the spacing between density peaks in their simulated kpc scale filaments to be 204 pc, lower but within reason compared to observations of similar scale filaments in \citet{Henshaw_2020} who find density peaks at spacings of $366^{+88}_{-77}$ pc. \citet{Elmegreen_1979} found apparent separations of molecular clouds to be of $\sim100$ pc formed through self-gravitational fragmentation out of 1.5 kpc "dust-lanes" (now referred to as filaments). In a recently submitted paper, Kormann et al. (submitted 2026) find spacings of density enhancements in elongated clouds to be 150-250 pc in the Split, Malpolon Cloud and Vela Ridge Cloud. These spacings are in line with our cluster spacings. However, they find higher spacings, between 250-380 pc, for the Radcliffe Wave, Natrix Cloud and Sagittarius Spur Extension (Kormann et al. submitted 2026). These higher spacings are directly in line with observations from \citet{Henshaw_2020}. 

A detailed dynamical analysis of a filament in Pillsworth et al. (submitted 2026) reveals that filament density peaks correlate very closely with velocity reversals centered on those peaks. These velocity reversals are the key to gravitational fragmentation because they represent gravitational infall onto the density peaks from both directions in the filament.

The theoretical spacing of fragmenting filaments modelled as an isolated self-gravitating cylinder is predicted to be about 4 times the width of the filament \citep{Inutsuka_1992}. Spacings of $\sim200$ pc (the average of our results and those in the literature) would correlate to a filament width of 50 pc. For a length to width ratio of about 10:1 for massive filaments, extrapolated from length to width ratios in \citep{Andr__2014}, a filament with a width of 50 pc would be about 0.5 kpc long. This is a factor of a few lower than our estimations for the length of cluster associated filaments being kpc-scale  \citep{Koletic_2026}.  Kormann et al. (submitted 2026) also note their spacings are a factor of 2-3 lower than theoretically predicted for structures of their measured width, indicating that gravitational fragmentation is dependent on additional physics such as magnetic field and pressure support and not correctly modelled by an isolated cylinder.  

The fact that our clusters have the highest probability of being spatially separated by 113 pc, in agreement with the observed density peak spacings, is evidence in support of our theory that clusters  arise by the fragmentation of supercritical filaments in the ISM. This is because we know they are spatially associated with filaments \citep{Koletic_2026, Henshaw_2020, Elmegreen_2011}, form from molecular clouds that fragment out of filaments \citep{zhao_filamentary_2024}, contain stars that form from smaller sub-pc filaments \citep{WellsPillsworth2025, Elmegreen_2011, Myers_2009}, and now have the highest probability to be separated at distances on the same scale as observed density fluctuations in filaments.

Furthermore, \citet{lapeer_2026} defines the break in the power-law, occurring at 218 pc for observed clusters aged $0-10$ Myr, as the correlation length, considered to be size of the largest hierarchically connected gas structures in the ISM. Simulations have extended the observed filamentary hierarchy well past 218 pc \citep{Koletic_2026, pillsworth_filamentary_2025}. Our break at 2500 pc, while much larger than that in \citep{lapeer_2026}, is in agreement with observed giant filaments \citep{Veena_2022}. However, in our simulations we consistently get filaments up to 10 kpc \citep{Koletic_2026, pillsworth_filamentary_2025}.

The arc length between the arms ranges from $\sim2 - 20$kpc over a galactic radius of $1-8$kpc. That the TPCF begins to exhibit an increasing trend at 2500 pc is likely a reflection of the spacings of clusters between arms. We believe this to be the case since the TPCF increase begins at 2500 pc and continues to just over $\sim 10$ kpc, similar to the minimum arc length between arms at 1 kpc. This is not inherently a mask artifact because the majority of new star formation, and therefore the locations of our 0-10 Myr star particles, are located along the spiral arms.

\section{Conclusion}\label{conclusion2}

We have created an isolated galaxy model for the gas and stellar dynamics of a spiral galaxy that reproduces the main features of NGC 628. Within this model we have gone on to show that the shocks associated with spiral arms produce dense filaments which in turn host the regularly spaced star clusters. In this work we have shown that this is a hierarchical process of structure formation and fragmentation that reverberates all the way down to star cluster scales, where we see their effects in the form of cluster spatial distribution. We also demonstrate that gas kinematics within the arms match cluster velocities, with arm and gas motions facilitating the randomization of cluster location over time.  

\noindent In particular, this paper has shown the following:

\begin{enumerate}

    \item Comparing the dynamics of our simulated galaxy to observations of NGC 628, we find the rotation curve, pattern speed, and co-rotation radius are in agreement. We find the rotation curve, initialized at 180 km/s, is maintained throughout the evolution. Measuring the tangential velocities of newly formed stars within the spiral arms at a galactic age of 327 Myr, we calculate a mean value of $204.10 \pm 11.16$ km/s ($181.12 \pm 23.06$ km/s) for arm 1 (arm 2). We calculate a pattern speed averaged over time, radius, and both arms, of $34.05 \pm 3.88$ km/s/kpc, agreeing with the observed pattern speed of $31.1 ^{+4.0}_{-2.9}$ km/s/kpc \citep{Williams_Schinnerer_2021}. Our co-rotation radius in arm 1 (arm 2) is $5.93 \pm 0.49$ kpc ($5.07 \pm 0.70$ kpc), in agreement with the average observed value of $4\pm2 $kpc (summarized by \citet{Scarano_2013} as cited by \citet{abdeen_2020}). All these properties from our simulations are in relative agreement with observations without specifically engineering our simulation to make it so.

    \item When star clusters first form they have the highest probability of being located 113 pc away from a neighbouring star cluster as shown from the cluster-cluster spatial correlation function in Figure \ref{fig:TCPF_inset}, consistent with fragmentation spacings in spiral arms from observations \citep[Kormann et al. submitted 2026,][]{Elmegreen_1979}. 

    \item Older clusters (80-100 Myr) that have decoupled from the gas filaments in which they formed follow a more random spatial distribution, as shown by the shallower slope in Figure \ref{fig:TCPF_inset}. This is likely caused by turbulence, shear, and spiral arm effects shifting their location in the galaxy. 
 
    \item Comparing our cluster spatial distributions to observations we find our power-law index of $-0.85\pm 0.11$ of simulated eYSCs exactly matches that of eYSCs in NGC 628 in the range our data overlaps.
    
    \item In Figure \ref{fig:three_panel} we investigate the cluster and gas kinematics within the arms. The star clusters all have velocities directed near-tangentially to the arms, following the inward flow of the velocity of the gas with magnitudes (100-$190\,\textrm{km} \textrm{s}^{-1}$) in line with the gas velocities along the arm (100-$200\,\textrm{km} \textrm{s}^{-1}$). The bubbles are associated with interior gas velocities of $10^3\,\textrm{km} \textrm{s}^{-1}$, an order of magnitude higher than the clusters, and are are generally directed into the diffuse inter-arm region. These interior velocities are in agreement with observations \citep{Kim_Ostriker_Raileanu_2017}.

    \item The projected gas density-weighted Mach number map in Figure \ref{fig:mach} aligns well with our filaments identified in \citep{Koletic_2026}. Applying our filament mask to the Mach number map returns an average Mach number of $62\pm34$, higher than the average outside the filaments $16\pm7$ and the global average $19\pm14$. The star clusters in the arms are associated with the highest Mach numbers, due to the supernovae produced by their most massive stars. The cavities blown our by supernovae have lower, near sub-sonic Mach values, though in areas of high cluster formation we see very high Mach values along superbubble walls, tracing the supernovae shock front.

\end{enumerate}

In general, our NGC 628-like simulation resembles NGC 628 in many properties. In our simulation, we find a population of star clusters closely associated with dense spiral arms. From theory, we know these spiral arms and supernovae induce shock waves in the gas that form filaments. When massive star clusters first form, they have spacings that are similar to the theoretical fragmentation spacings of large-scale filaments. Over time, we see star clusters become more randomly distributed. As they age, some stars go supernova, disrupting the gas as they blow out cavities extending into the inter-arm region. It is these gas motions from shocks, driven by supernovae and spiral arms, that work to redistribute the clusters throughout the galaxy.

\begin{acknowledgments}
The authors thank an anonymous referee for their insightful commentary which strengthened the paper. We also thank Dr. Jerry Sellwood for the initial particle file to set up the simulation and invaluable discussion on  galactic dynamics. Thanks also to Drew Lapeer for the observed NGC 628 TPCF data, Jiayi Sun for NGC 628 radial gas data, Johnathan Henshaw for discussions of observed fragmentation patterns in galactic filaments and molecular clouds, and James Wadsley and Christine Wilson for comments on an early version of the manuscript. The computational resources that made this project possible are due to a grant to REP from the Digital Research Alliance of Canada for the Fir computing cluster. RP acknowledges funding support from an NSERC Canada Graduate Scholarship - Doctoral. REP acknowledges the generous funding support of an NSERC Discovery Grant. The data from this work is available upon reasonable request to the corresponding author. 

\end{acknowledgments}

%% To help institutions obtain information on the effectiveness of their 
%% telescopes the AAS Journals has created a group of keywords for telescope 
%% facilities.
%
%% Following the acknowledgments section, use the following syntax and the
%% \facility{} or \facilities{} macros to list the keywords of facilities used 
%% in the research for the paper.  Each keyword is check against the master 
%% list during copy editing.  Individual instruments can be provided in 
%% parentheses, after the keyword, but they are not verified.

%% Similar to \facility{}, there is the optional \software command to allow 
%% authors a place to specify which programs were used during the creation of 
%% the manuscript. Authors should list each code and include either a
%% citation or url to the code inside ()s when available.
\software{matplotlib \citep{matplotlib}, astropy \citep{astropy_2013, astropy_2018, astropy_2022}, scipy \citep{scipy}, pandas \citep{pandas, the_pandas_development_team_2025_17229934}, powerlaw \citep{powerlaw}, numpy \citep{numpy}, HDBSCAN \citep{campello_density-based_2013}, astroML \citep{astroML}
}

%% Appendix material should be preceded with a single \appendix command.
%% There should be a \section command for each appendix. Mark appendix
%% subsections with the same markup you use in the main body of the paper.
%%
%% Each Appendix (indicated with \section) will be lettered A, B, C, etc.
%% The equation counter will reset when it encounters the \appendix
%% command and will number appendix equations (A1), (A2), etc. The
%% Figure and Table counter will not reset.
\clearpage
\appendix \label{appA}

\section{Rotation Curve and Angular Frequency at Earlier Times}
\begin{figure*}[htbp]
    \centering
    \includegraphics[width=1\linewidth]{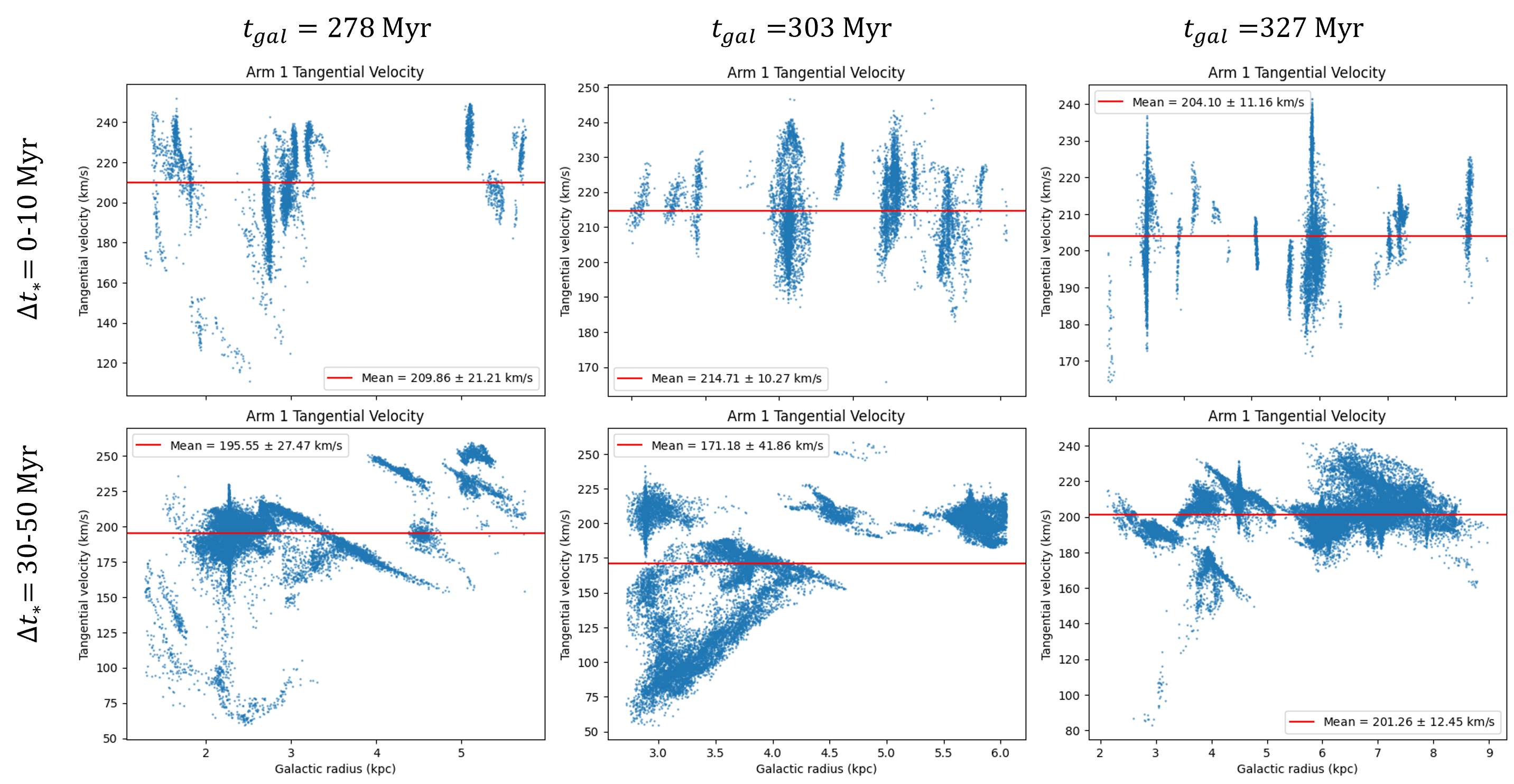}
    \caption{The tangential velocity of star particles in Arm 1 calculated for star particles in two age bins (0-10 Myr and 30-50 Myr) and across three different galaxy ages (278, 303, 327 Myr).}
    \label{fig:Rotation_curve_extra_arm1}
\end{figure*}

\begin{figure*}[htbp]
    \centering
    \includegraphics[width=1\linewidth]{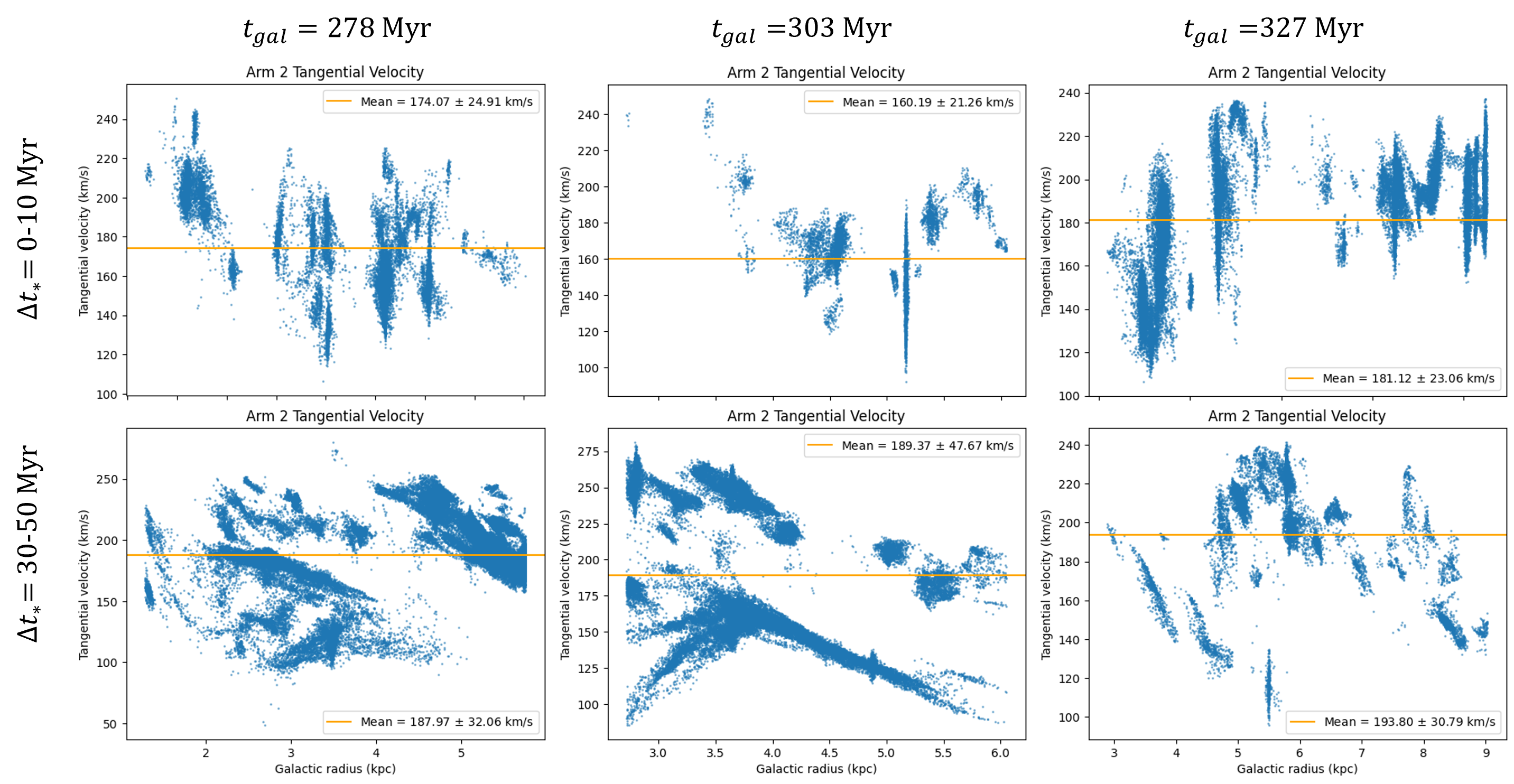}
    \caption{The tangential velocity of star particles in Arm 2 calculated for star particles in two age bins (0-10 Myr and 30-50 Myr) and across three different galaxy ages (278, 303, 327 Myr).}
    \label{fig:Rotation_curve_extra_arm2}
\end{figure*}

Here we present the tangential velocity of star particles in the arms in three different frames (278, 303, and 327 Myr) for star particles between 0-10 and 30-50 Myr old in Figures \ref{fig:Rotation_curve_extra_arm1} and \ref{fig:Rotation_curve_extra_arm2}. In Table \ref{table:extravel} we present the average values of these velocities for each stellar age bin in each arm, and the average over both age bins for each arm. Comparing these values to the initialized $180 \pm 9$ km/s we reach the same conclusion as detailed in \S \ref{sec:Gal_dynamics}; Arm 2 matches well with the rotation curve, whereas the average value calculated for arm 1 falls slightly short within the uncertainty. 

\begin{table}[htbp]
  \centering
  \begin{tabular}{l  cc }
    \toprule
     & \multicolumn{2}{c}{Average tangential velocity (km/s)}  \\
    \cmidrule(lr){2-3}
    $\Delta t_*$ (Myr) & Arm 1 & Arm 2  \\
    \midrule
    0-10 & $209.56 \pm 8.69$ & $171.79\pm13.35$  \\
    30-50 & $183.33 \pm 17.20$ & $190.38 \pm 21.73$  \\
    \hline
    Average & $199.44\pm9.63$ & $181.09\pm12.75$  \\
    \bottomrule
  \end{tabular}
  \caption{Average tangential velocities of star particles in the arms, calculated from mean velocities in Figures \ref{fig:Rotation_curve_extra_arm1} and \ref{fig:Rotation_curve_extra_arm2}.}\label{table:extravel}
\end{table}

\clearpage

%\begin{figure*}
%    \centering
%    \includegraphics[width=1\linewidth]{Angular_frequency_extra_arm1.png}
%    \caption{}
%    \label{fig:Angular_freq_extra_arm1}
%\end{figure*}

%\begin{figure*}
%    \centering
%    \includegraphics[width=1\linewidth]{Angular_frequency_extra_arm2.png}
%    \caption{}
%    \label{fig:Angular_freq_extra_arm2}
%\end{figure*}

\bibliography{sample701.bib}{}
\bibliographystyle{aasjournalv7}

%% This command is needed to show the entire author+affiliation list when
%% the collaboration and author truncation commands are used.  It has to
%% go at the end of the manuscript.
%\allauthors

%% Include this line if you are using the \added, \replaced, \deleted
%% commands to see a summary list of all changes at the end of the article.
%\listofchanges

\end{document}